# Growth rates of catalytic gate sets and the cost of Clifford+$T$ rotation synthesis

Yevgen Kotukh

Department of Information Technology, Yevhenii Bereznyak Military Academy, Kyiv, Ukraine

**Abstract**

Motlagh and Azad recently showed that three reusable catalyst qubits roughly halve the expected $T$-count of mixed-fallback synthesis of single-qubit rotations. We ask what fixes the size of this gain and how far it can be pushed. First, we classify single-qubit phase-kickback catalysts by exact enumeration of all 294 840 single-qubit Clifford+$T$ operators with $T$-count at most $12$: the three catalysts of Motlagh and Azad realise every kickback phase available with at most four $T$ gates, and the first new phases cost five. Second, we treat a catalyst bank $B$ as a weighted gate set. We give a normal form for the group it generates, an upper bound on the number of exactly implementable operators of a given $T$-cost by an explicit rational generating function, and its exponential growth rate $\rho_B$. Third, we test the hypothesis that the cost of synthesis scales as $1/\log_2 \rho_B$, which extends the $\log_b(1/\varepsilon)$ scaling of Bocharov, Roetteler and Svore to catalytic gate sets. With no fitted parameter it reproduces the three published slope ratios to within $2\,\%$. In our own optimiser of mixed-fallback protocols, run on seven banks including three that were not studied before, the fitted slopes equal $\kappa/(2\log_2 \rho_B)$ with $\kappa$ between 1.28 and 1.36 while the slopes themselves vary by a factor of 2.2; relative to plain Clifford+$T$ the measured slope ratios lie 1.6–5.5 % below the prediction, a small but statistically significant deviation. Fourth, the same hypothesis fails for deterministic, measurement-free catalytic synthesis, where the measured ratios deviate by between $-26\,\%$ and +46 %; catalysts nevertheless reduce the mean deterministic $T$-count at $\varepsilon = 2^{-9}$ by 37–71 %. Finally, the growth rate implies that single-qubit kickback catalysis is nearly saturated by the three known catalysts, and we show that the catalysts cannot be prepared exactly in Clifford+$T$ but that their preparation error enters the error budget only once.

## Introduction

Approximating a single-qubit rotation $R_z(\theta)$ by Clifford and $T$ gates is the most frequent non-Clifford subroutine of fault-tolerant algorithms. Ancilla-free synthesis needs about $3\log_2(1/\varepsilon)$ $T$ gates in the typical case [2]. Measurement-assisted circuits do better: repeat-until-success circuits [3] and probabilistic circuits with fallback [4] bring the expected cost to about $\log_2(1/\varepsilon)$, and mixing over- and under-rotated approximations converts the leading coherent error into an incoherent one and halves the cost again [5, 6]. Combining both, Kliuchnikov *et al.* [7] report an empirical mean of $0.53\log_2(1/\varepsilon) + 4.86$ for mixed fallback.

Motlagh and Azad [1] lowered this to $0.290\log_2(1/\varepsilon) + 0.28$ by adding three reusable *catalyst* qubits. A catalyst is an ancillary state that enables an operation and is returned unchanged [8, 9]. Their bank $\mathcal{B}_3 = \Gamma_3 \otimes B_- \otimes B_+$ supplies the exact phases $P(\pi/3)$ at two $T$ gates and $P(k\Phi_\pm)$ at $|k| + 2$ $T$ gates, with $\Phi_\pm = \arccos\left((2 \pm \sqrt{2})/4\right)$; a single catalyst $\Gamma_3$ already gives $0.327\log_2(1/\varepsilon) + 0.05$ and a five-qubit bank $0.279\log_2(1/\varepsilon) + 0.34$. They also prove lower bounds whose leading coefficient for an $m$-qubit bank is $1/\left(2^{m+1}\log_2\left(1+\sqrt{2}\right)\right)$, and they name as open the gap between these bounds and the constructions as well as the cost of preparing and maintaining the catalysts.

This paper addresses three questions raised by that work. Which catalysts exist at low cost? What determines the leading coefficient that a given bank achieves, and why do the returns diminish ($0.327$, $0.290$, $0.279$)? What does it cost to supply the catalysts?

### Results.

*Classification* (Section 2). A single-qubit Clifford+$T$ operator $U$ yields a kickback catalyst exactly when its rotation axis is orthogonal to a Pauli axis, i.e. $\mathrm{tr}(QU) = 0$ for a Pauli $Q$. Exact arithmetic over all 294 840 operators with $T$-count $\leq 12$ shows that $\Gamma_3$, $B_+$, $B_-$ exhaust the kickback phases available at $T$-count $\leq 4$.

*Growth rate* (Section 3). The operators implementable exactly with a bank $B$ form a group $G_B$ with a normal form. The number of Clifford cosets of $T$-cost $t$ is bounded by the coefficients of $1 + 3F_B/(1 - 2F_B)$ for an explicit $F_B$, with equality verified to the depth we could enumerate, so that it grows at most as $\rho_B^t$, with $\rho = 2$, $3.480$, $4.103$, $4.319$ for no catalyst, $\Gamma_3$, $\mathcal{B}_3$, $\mathcal{B}_5$.

*A test of the growth-rate hypothesis* (Sections 4–6). Bocharov, Roetteler and Svore showed that fallback protocols cost $\log_b(1/\varepsilon) + O\left(\log\log(1/\varepsilon)\right)$ with $b$ tied to the expansion of the gate set [4]. We take $b = \rho_B$ for catalytic gate sets with their $T$-prices. The resulting prediction, slope ratio = $1/\log_2 \rho_B$ relative to plain Clifford+$T$, agrees with the published fits to within 2 % and with our own mixed-fallback optimiser on seven banks to within 5.5 %, but it does not describe deterministic catalytic synthesis.

*Saturation* (Section 7). Under the hypothesis, adding every further single-qubit kickback phase found up to $T$-count $11$ lowers the predicted slope by 0.49 %.

*Catalyst supply* (Section 8). A kickback catalyst that can be prepared exactly yields only multiples of $\pi/4$, so the useful ones must be approximated; their infidelity $p$ contributes at most $2p$ to the diamond error of the whole computation, independently of the number of uses.

**What is and is not claimed.** The classification, the normal form, the counting bound, the preparation results and one lower bound for deterministic synthesis are proved (Appendix A). Equality in the counting bound is a theorem for $\Gamma_3$ [10] and a computer-verified statement at bounded depth otherwise. The growth-rate hypothesis is a heuristic supported by numerics; our mixed-fallback optimiser is a simplified model and not a reimplementation of the compiler of Ref. [1]. Table 9 lists the status of every claim.

## Kickback catalysts and their classification

Let $\omega = e^{i\pi/4}$, $T = \mathrm{diag}(1, \omega)$ and $P(\varphi) = \mathrm{diag}\left(1, e^{i\varphi}\right)$. We identify $PU(2)$ with $SO(3)$, so that $P(\varphi)$ is the rotation $R_z(\varphi)$, and write $\mathcal{C}$ for the single-qubit Clifford group modulo phases, the rotation group of the cube. Errors are diamond-norm distances; for two unitary channels whose relative rotation angle is $\beta$ this is $2\sin(\beta/2)$.

Write a non-scalar $U \in U(2)$ as $e^{i\phi}\exp(-i\alpha\, \hat{n} \cdot \vec{\sigma}/2)$, with eigenvectors $c$, $c^\perp$ and eigenvalues $\lambda = e^{i\phi}e^{-i\alpha/2}$, $\lambda' = e^{i\phi}e^{i\alpha/2}$.

**Lemma 1** (Kickback [1])**.** *Let $Q$ be a Pauli with $Qc \propto c^\perp$, and let $W_U = Z_d\, CQ\, (I \otimes U)\, CQ$ act on data and catalyst, where $CQ$ applies $Q$ to the catalyst if the data qubit is $|1\rangle$. Then $W_U = \lambda P(\theta) \otimes |c\rangle\langle c| + \lambda' P(-\theta) \otimes |c^\perp\rangle\langle c^\perp|$ with $e^{i\theta} = -\lambda'/\lambda$, and $W_U$ uses only the $T$ gates of $U$.*

**Lemma 2** (Criterion)**.** *For a Pauli $Q$: $Qc \propto c^\perp$ iff $\hat{n} \cdot \hat{e}_Q = 0$ iff $\mathrm{tr}(QU) = 0$.*

Thus $U$ gives a catalyst when its axis lies in a coordinate plane. The property is invariant under Clifford conjugation. The phase is $\theta = \pi + \alpha$; since $P(\pi/2)$ is Clifford and $P(\pi/4) = T$, only $\theta$ modulo $\pi/2$ and up to sign matters, which is captured exactly by $\cos 4\theta$.

**Lemma 3** (Finite order)**.** *If $U$ has entries in $\mathbb{Q}(\omega)$ then $\tau(U) = |\mathrm{tr}U|^2 = 2 + 2\cos\alpha \in \mathbb{Q}(\sqrt{2})$, and $U$ has finite order in $PU(2)$ iff $\tau \in \{0,1,2,3,4,2 \pm \sqrt{2}\}$.*

**Proposition 1** (Classification, exact computation)**.** *Enumerate the 294 840 single-qubit Clifford+$T$ operators of $T$-count $1, \ldots, 12$ by Matsumoto–Amano normal forms [12, 13] in exact arithmetic over $\mathbb{Z}[\omega]$, and group the kickback-compatible ones by $\cos 4\theta \in \mathbb{Q}(\sqrt{2})$. The classes that first appear at each $T$-count up to $6$ are those of Table 1. In particular $\Gamma_3$, $B_+$, $B_-$ realise every single-qubit kickback phase available at $T$-count $\leq 4$; two new phases appear at $T$-count $5$ and one at $T$-count $6$.*

**Lemma 4** (Cost of powers)**.** *For $U = THTSHT$ and $U = THT^\dagger SHT$ the $T$-count of $U^k$ is exactly $k + 2$ for every $k \geq 1$.*

**Table 1.** Kickback phases of single-qubit Clifford+$T$ operators by the $T$-count at which they first appear (exact arithmetic). $\tau = |\mathrm{tr}U|^2$; $\theta$ is the kickback phase reduced modulo $\pi/2$ and sign to $[0^\circ, 45^\circ]$, so that $\Phi_- = 81.58^\circ$ appears as $8.42^\circ$. At $T$-counts $7$ to $12$ a further 6, 4, 12, 7, 24, 14 classes appear that are not multiples of $\Phi_\pm$ (93 classes in total up to $T$-count $12$).

| First $T$-count | $\tau$ | $\theta$ (deg) | Finite order | Phase |
|:---:|:---:|---:|:---:|:---|
| 1 | $0$ | 0.0000 | yes | Clifford phase |
| 2 | $1$ | 30.0000 | yes | $\pi/3$ ($\Gamma_3$) |
| 3 | $2 - \sqrt{2}$ | 45.0000 | yes | $\pi/4$ (the $T$ gate) |
| 3 | $1 - 1/2\sqrt{2}$ | 31.3997 | no | $\Phi_+$ ($B_+$) |
| 3 | $1 + 1/2\sqrt{2}$ | 8.4211 | no | $\Phi_-$ ($B_-$) |
| 4 | $3/2 + \sqrt{2}$ | 27.2006 | no | $2\Phi_+$ |
| 4 | $3/2 - \sqrt{2}$ | 16.8421 | no | $2\Phi_-$ |
| 5 | $1/2 + 1/4\sqrt{2}$ | 34.9753 | no | new |
| 5 | $5/2 + 1/4\sqrt{2}$ | 25.2632 | no | $3\Phi_-$ |
| 5 | $1/2 - 1/4\sqrt{2}$ | 22.0622 | no | new |
| 5 | $5/2 - 1/4\sqrt{2}$ | 4.1991 | no | $3\Phi_+$ |
| 6 | $9/4 - \sqrt{2}$ | 35.5989 | no | $4\Phi_+$ |
| 6 | $9/4 + \sqrt{2}$ | 33.6842 | no | $4\Phi_-$ |
| 6 | $1/4$ | 28.9550 | no | new |

The catalysts of Ref. [1] appear as follows: $\Gamma_3$ is the real eigenvector of $THT$ ($\theta = \pi/3$), $B_+$ and $B_-$ are those of $THTSHT$ and $THT^\dagger SHT$ ($\theta = \Phi_\pm$). Lemma 4 reproduces their fused cost $|k| + 2$ for $P(k\Phi_\pm)$ and shows it cannot be lowered within single-qubit kickback circuits. Their fourth catalyst $C_7$, for $\theta_7 = \arctan\left(1/\sqrt{7}\right)$, is an entangled two-qubit state and lies outside this classification; we take its cost $|k| + 2$ from Ref. [1].

## The catalytic gate set as a group

A bank $B$ makes a set of $z$-phases available on any qubit, each at a $T$-price. Modulo the Clifford phase $P(\pi/2)$ these are the classes

$$\varphi = j\frac{\pi}{12} + \sum_i k_i\,\Theta_i, \qquad \nu(\varphi) = c_{12}(j) + \sum_{i:\,k_i \neq 0} (|k_i| + 2),$$

where $j \in \{0, \ldots, 5\}$ with $c_{12} = (0,3,2,1,2,3)$ if $\Gamma_3 \in B$ and $j \in \{0,3\}$ otherwise, and $\Theta_i$ runs over the irrational generators of the bank $(\Phi_+, \Phi_-, \theta_7)$. Let $G_B \subset SO(3)$ be the group generated by $\mathcal{C}$ and these phases, and let the cost of $g \in G_B$ be the least total price of a word for it. Put

$$F_B(x) = \sum_{\varphi \neq 0} x^{\nu(\varphi)} = \left(\sum_j x^{c_{12}(j)}\right)\left(1 + \frac{2x^3}{1-x}\right)^g - 1, \tag{1}$$

with $g$ the number of irrational generators.

**Theorem 1** (Normal form and counting bound)**.** *Every coset $g\mathcal{C}$ of cost $t$ has a representative $R_{a_1}(\varphi_1) \cdots R_{a_m}(\varphi_m)$ with coordinate axes $a_{i+1} \neq a_i$ and $\sum_i \nu(\varphi_i) = t$. Hence the number $N_B(t)$ of cosets of cost exactly $t$ satisfies*

$$\sum_{t \geq 0} N_B(t)\,x^t \;\preccurlyeq\; 1 + \frac{3F_B(x)}{1 - 2F_B(x)}$$

*coefficientwise, and $N_B(t) \leq 3/2\,\rho_B^t$, where $\rho_B = 1/x_*$ and $2F_B(x_*) = 1$.*

For plain Clifford+$T$, $F = x$ and the bound is the Matsumoto–Amano count $N(t) = 3 \cdot 2^{t-1}$, so $\rho = 2$. For $\Gamma_3$ the group is generated by the cube group and a rotation by $\pi/12$ about a fourfold axis; Radin and Sadun proved that such a group is the amalgam $D_{24} *_{D_4} S_4$ [10, 11], which gives equality for all $t$. It is the Clifford-cyclotomic gate set of Ref. [14] with catalytic prices.

**Proposition 2** (No short relations, computer-assisted)**.** *Breadth-first enumeration finds exactly $[x^t]\left(1 + 3F_B/(1 - 2F_B)\right)$ distinct cosets of cost $t$ for no catalyst ($t \leq 15$), $\Gamma_3$ ($t \leq 10$), $\mathcal{B}_3$ ($t \leq 8$) and $\mathcal{B}_5$ ($t \leq 7$). Distinct normal-form words are separated by at least $2.7 \cdot 10^{-4}$ in a complete coset invariant, against a rounding error of order $10^{-15}$.*

**Conjecture 1.** *For every bank, $G_B \cong \mathcal{C} *_{D_4} (\Lambda_B \rtimes \mathbb{Z}_2)$, where $\Lambda_B$ is the group of available phases; equivalently, equality holds in Theorem 1 for all $t$.*

Table 2 lists $\rho_B$ for the banks used below. One consequence of Theorem 1 is rigorous:

**Proposition 3** (Deterministic lower bound)**.** *If every $R_z(\vartheta)$ is within diamond distance $\varepsilon$ of an element of $G_B$ of cost at most $t$, then $t \geq \log_{\rho_B}(1/\varepsilon) - O(1)$.*

This bound concerns words in Cliffords and the priced phases; it does not cover measurements or other uses of the catalysts.

# The growth-rate hypothesis

**Mixed fallback.** A fallback attempt [4] uses one ancilla and any exactly implementable single-qubit operator $g = \begin{pmatrix} u & -\bar{v} \\ v & \bar{u} \end{pmatrix}$: the circuit $C(ZX)\,(I \otimes g)\,\mathrm{CNOT}$ followed by a measurement of the ancilla applies the exact rotation $\mathrm{diag}(u, \bar{u})/|u|$ to the data with probability $p = |u|^2$ and $\mathrm{diag}(v, \bar{v})/|v|$ otherwise, after which a correction is applied. A mixture of attempts whose success angles straddle the target cancels the first-order error [5, 6, 7], so offsets $\delta \sim \sqrt{\varepsilon}$ suffice. With a bank, $g$ ranges over $G_B$ at its $T$-cost. If the success angles of the roughly $\rho_B^t$ operators of cost at most $t$ are spread like independent uniform points, a straddling pair first appears when $\rho_B^t \sqrt{\varepsilon} \sim 1$, that is

$$\mathbb{E}[T] \approx \frac{1}{2\log_2 \rho_B} \log_2(1/\varepsilon) + \text{lower order}. \tag{2}$$

For $\rho = 2$ this is the known $0.5\log_2(1/\varepsilon)$ of mixed fallback [7]; in general it is the $\log_b(1/\varepsilon)$ of Ref. [4] with $b = \rho_B$, halved by mixing. Failed attempts and their corrections add a cost that is not small at accessible precision. We therefore write a fitted slope as $\kappa/(2\log_2 \rho_B)$ and test the weaker statement that the overhead factor $\kappa$ is a property of the protocol and compiler and does not depend on the bank. Equivalently, for *ratios* of fitted slopes between banks,

$$\frac{\mathrm{slope}(B)}{\mathrm{slope}(\emptyset)} \stackrel{?}{=} \frac{1}{\log_2 \rho_B}. \tag{3}$$

The ratio (3) was fixed as the test statistic before the experiments of Section 5 were run; it has no adjustable parameter.

**Deterministic synthesis.** For words without measurements the analogous statement is a cost of $3\log_{\rho_B}(1/\varepsilon)$. It holds for Clifford+$T$ and other “golden” gate sets whose words cover $PU(2)$ optimally [15, 16]. There is no general reason for the cost-balls of $G_B$ to cover optimally, least of all near the special circle of $z$-rotations.

**Published fits.** Table 3 compares (3) with the two-parameter fits of Ref. [1]. The agreement is within $2\,\%$ with no adjustable parameter; in the other form, $\kappa$ lies between $1.16$ and $1.18$ for all four banks. Three points from one compiler do not establish a law, which motivates the tests below.

**Table 2.** Growth rates of catalytic gate sets. $g$ is the number of irrational generators; $1/\log_2 \rho_B$ is the predicted slope relative to plain Clifford+$T$. The banks $B_+$, $B_+ \otimes B_-$ and $\Gamma_3 \otimes B_+$ were not studied in Ref. [1].

| Bank $B$ | Phases | $g$ | $\rho_B$ | $\log_2 \rho_B$ | $1/\log_2 \rho_B$ |
| --- | --- | --- | --- | --- | --- |
| none (Clifford+$T$) | $\pi/4$ | 0 | 2.0000 | 1.0000 | 1.0000 |
| $\Gamma_3$ | $j\pi/12$ | 0 | 3.4798 | 1.7990 | 0.5559 |
| $B_+$ | $\pi/4,\ k\Phi_+$ | 1 | 2.9399 | 1.5558 | 0.6428 |
| $B_+ \otimes B_-$ | $\pi/4,\ k\Phi_\pm$ | 2 | 3.3592 | 1.7481 | 0.5720 |
| $\Gamma_3 \otimes B_+$ | $j\pi/12,\ k\Phi_+$ | 1 | 3.8389 | 1.9407 | 0.5153 |
| $\mathcal{B}_3$ | $j\pi/12,\ k\Phi_\pm$ | 2 | 4.1033 | 2.0368 | 0.4910 |
| $\mathcal{B}_5$ | $j\pi/12,\ k\Phi_\pm,\ k\theta_7$ | 3 | 4.3192 | 2.1108 | 0.4738 |

**Table 3.** Published two-parameter slopes of Ref. [1] against the growth-rate prediction. $\kappa = 2\log_2 \rho_B \times$slope is the slope in units of $1/(2\log_2 \rho_B)$.

| Bank | Published slope | $\kappa$ | Ratio to none | $1/\log_2 \rho_B$ | Deviation |
| --- | --- | --- | --- | --- | --- |
| none (Clifford+$T$) | 0.580 | 1.160 | 1.000 | 1.000 | – |
| $\Gamma_3$ | 0.327 | 1.177 | 0.564 | 0.556 | $+1.4\,\%$ |
| $\mathcal{B}_3$ | 0.290 | 1.181 | 0.500 | 0.491 | $+1.8\,\%$ |
| $\mathcal{B}_5$ | 0.279 | 1.178 | 0.481 | 0.474 | $+1.5\,\%$ |

# Test 1: mixed fallback on seven banks

**Optimizer.** For each bank we enumerate all normal-form words up to a cost $t_{\max}$ (between 11 and 22, up to $1.1 \cdot 10^8$ candidates per bank) and record, for every way of using a word as $g$, its cost $c$, success probability $p \geq 0.6$ and success angle. For a target $\theta$ and $\varepsilon = 2^{-L}$ we minimise the expected $T$-count over probabilistic mixtures of single attempts,

$$\min_{w \geq 0,\, \sum w = 1} \sum_i w_i \left[c_i + (1 - p_i)\, \bar{C}(L_i)\right] \quad \text{s.t.} \quad \sum_i w_i \left[p_i (1 - \cos \delta_i) + (1 - p_i) 2^{-L_i}\right] + \left| \sum_i w_i\, p_i \sin \delta_i \right| \leq \varepsilon,$$

a linear program. Here $\delta_i$ is the offset of the success angle, a failed attempt is followed by a correction synthesised to precision $2^{-L_i}$, $L_i \in \{L, L - 2, \ldots, L - 10\}$, and $\bar{C}(L)$ is the mean cost of the same protocol at precision $L$, determined self-consistently. The constraint is a valid upper bound on the diamond distance because the success branches are exact $z$-rotations, for which a mixture with offsets $\delta_i$ has error $\left|\sum_i q_i \left(1 - e^{i\delta_i}\right)\right|$. All online $T$ gates are counted, including failed attempts and corrections; catalysts are supplied in advance, as in Ref. [1].

The model is simpler than the compiler of Ref. [1]: one attempt per round, a mean-field treatment of the correction, no accumulation of the phase over several successes and no cancellation between failure branches. Its costs are therefore achievable upper bounds.

**Validation.** Over $14 \leq L \leq 26$ our mean costs for $\Gamma_3$, $\mathcal{B}_3$ and $\mathcal{B}_5$ lie within 0.47 $T$ gates of the published two-parameter fits (Fig. 1a). Without catalysts our cost is higher than the published fit, by 0.35 $T$ at $L = 14$ and 1.46 $T$ at $L = 26$, so that our optimiser is relatively weaker for plain Clifford+$T$ than the compiler of Ref. [1]. The results do not depend on the numerical parameters of the search: extending it from two to four cost levels beyond the first admissible pair changes the mean cost by less than 0.003 $T$; lowering the probability threshold from $0.6$ to $0.5$ changes it by less than 0.006 $T$; and the self-consistent correction cost converges to the same values, within 0.003 $T$, from an initial guess of zero and from a bank-independent initial guess (Appendix B).

**Result.** Table 4 and Fig. 1 give the slopes fitted on 1024 random angles for $12 \leq L \leq 26$, the range in which fewer than $2\,\%$ of the searches were limited by $t_{\max}$ for every bank. Across the seven banks the slope varies by a factor of 2.2, from 0.679 to 0.310, while $\kappa = 2\log_2 \rho_B \times \text{slope}$ stays between 1.28 and 1.36. The growth rate thus accounts for the variation of the slope between banks to within a few per cent. This includes $B_+$ alone, $B_+ \otimes B_-$ and $\Gamma_3 \otimes B_+$, for which no data existed when the prediction was made.

The agreement is not exact. All six measured slope ratios lie below $1/\log_2 \rho_B$, by 1.6 % to 5.5 %, and for five of the six banks the prediction is outside the $95\,\%$ bootstrap interval. The deviation depends on the fit window (Table 8): it ranges from $+1\,\%$ to $-8\,\%$ over the windows we tried and grows when low precisions are excluded. In our optimiser the plain Clifford+$T$ gate set has the largest overhead, $\kappa = 1.36$, against $1.28$–$1.34$ for the catalytic banks. The published fits deviate in the opposite direction, by $+1.4\,\%$ to $+1.8\,\%$ (Table 3). We conclude that (3) holds at the level of about $5\,\%$ in two different compilers, and that the residual reflects how well a given compiler handles failed attempts for a given gate set; our data cannot decide whether it vanishes asymptotically.

**Table 4.** Mixed-fallback optimiser: least-squares slope of the mean expected $T$-count over $12 \leq L \leq 26$ ($1024$ random angles; $95\,\%$ bootstrap intervals over angles). $\kappa = 2\log_2 \rho_B \times$slope. The last column is the deviation of the measured slope ratio from $1/\log_2 \rho_B$.

| Bank | Slope | $\kappa$ | Ratio to none | $1/\log_2 \rho_B$ | Deviation |
| --- | --- | --- | --- | --- | --- |
| none (Clifford+$T$) | 0.679 (0.667–0.691) | 1.358 | 1 | 1.000 | – |
| $\Gamma_3$ | 0.360 (0.353–0.367) | 1.295 | 0.530 (0.521–0.539) | 0.556 | $-4.7\,\%$ |
| $B_+$ | 0.417 (0.409–0.425) | 1.298 | 0.614 (0.604–0.625) | 0.643 | $-4.4\,\%$ |
| $B_+ \otimes B_-$ | 0.383 (0.375–0.389) | 1.337 | 0.563 (0.553–0.573) | 0.572 | $-1.6\,\%$ |
| $\Gamma_3 \otimes B_+$ | 0.331 (0.324–0.337) | 1.284 | 0.487 (0.478–0.496) | 0.515 | $-5.5\,\%$ |
| $\mathcal{B}_3$ | 0.320 (0.313–0.326) | 1.302 | 0.471 (0.462–0.479) | 0.491 | $-4.1\,\%$ |
| $\mathcal{B}_5$ | 0.310 (0.304–0.316) | 1.308 | 0.456 (0.447–0.465) | 0.474 | $-3.7\,\%$ |

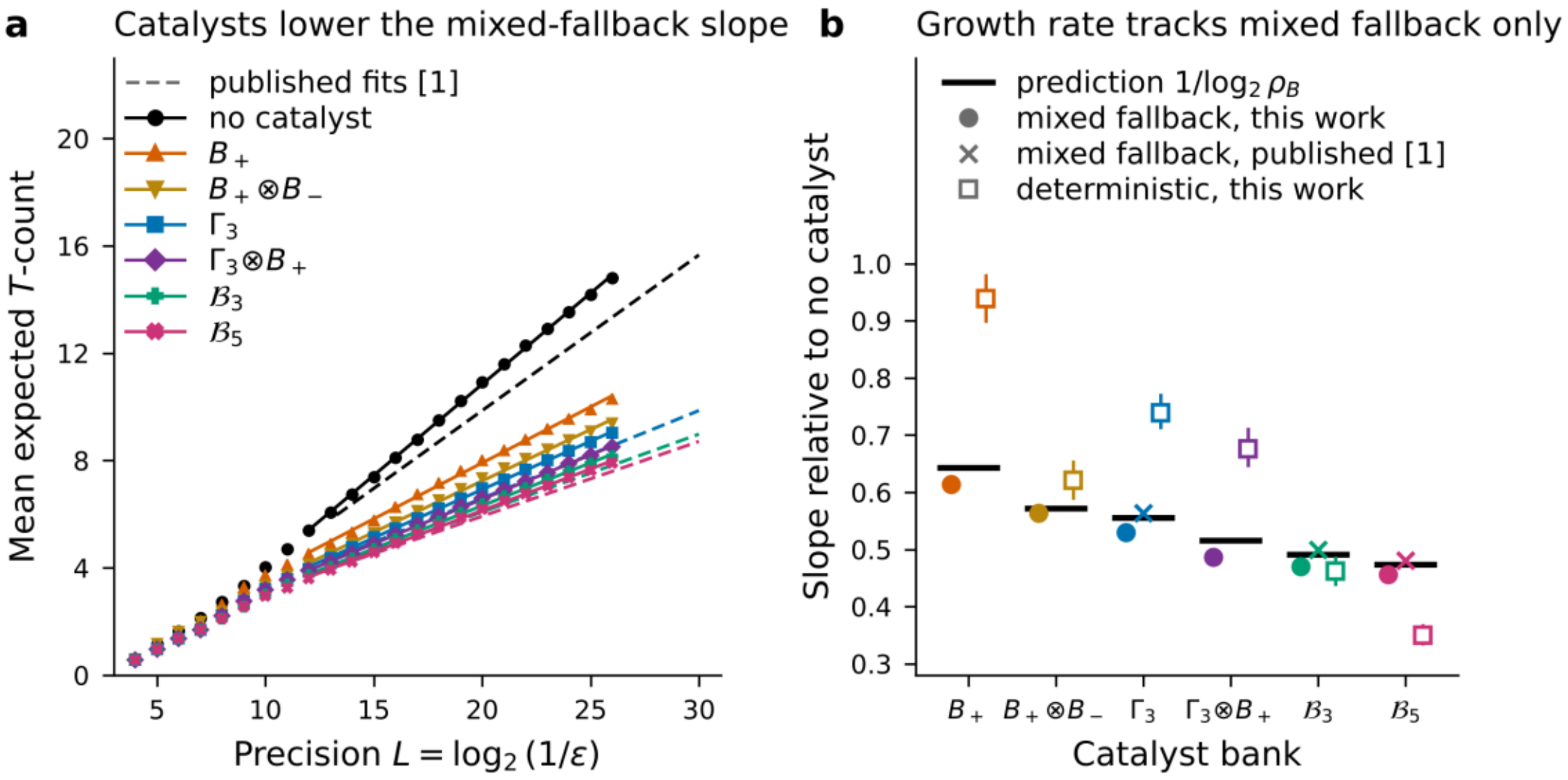

**Figure 1.** Mixed-fallback synthesis with catalyst banks. (a) Mean expected $T$-count of our optimiser on 1024 random angles (markers) with least-squares lines over $12 \leq L \leq 26$; dashed lines are the published two-parameter fits of Ref. [1], numbered [1] in the panel. (b) Fitted slope relative to plain Clifford+$T$ for each catalytic bank: prediction $1/\log_2 \rho_B$ (black bars), mixed fallback in our optimiser (filled circles), published mixed-fallback fits (crosses) and deterministic synthesis (open squares, Section 6, $5 \leq L \leq 9$). Vertical bars are $95\,\%$ bootstrap intervals over angles; for mixed fallback they are about the size of the markers. All costs count online $T$ gates with catalysts supplied in advance; $L = \log_2(1/\varepsilon)$ with $\varepsilon$ the diamond-norm error.

# Test 2: deterministic catalytic synthesis

A word in Cliffords and catalytic phases is a deterministic circuit with no measurement or feed-forward. We computed the cheapest word within diamond distance $2^{-L}$ of $R_z(\theta)$ for 512 random angles by a meet-in-the-middle search over pairs of normal-form words, complemented by purely diagonal words (a single catalytic phase). For $\Gamma_3$ a full enumeration to cost $12$ agrees with the search on all but $1\,\%$ of the angles.

Catalysts help substantially (Table 5, Fig. 2): at $L = 9$ the mean $T$-count drops from $27.5$ to $16.2$ with $\Gamma_3$, to $10.0$ with $\mathcal{B}_3$ and to $8.0$ with $\mathcal{B}_5$. But the slope ratios do not follow (3): the prediction lies outside the $95\,\%$ interval for every bank, with deviations of both signs. Two mechanisms are visible.

*Covering of the diagonal circle.* For $\Gamma_3$ the number of group elements of cost up to the mean cost grows as $\varepsilon^{-3.9}$ instead of the $\varepsilon^{-3}$ of optimal covering, while for Clifford+$T$ the same analysis gives $\varepsilon^{-3.1}$. The cost-balls of $G_{\Gamma_3}$ approximate $z$-rotations less efficiently than their size suggests.

*Diagonal regime.* With $g \geq 2$ irrational catalysts the phases $j\pi/12 + \sum_i k_i\,\Theta_i$ of cost at most $t$ number $\Theta(t^g)$ and are dense on the circle, so a single catalytic phase reaches $\varepsilon \sim t^{-g}$ with no Hadamard at all. In the accessible range this power law beats the exponential regime: for $\mathcal{B}_5$ a purely diagonal word is optimal for more than $99\,\%$ of the angles up to $L = 11$.

**Table 5.** Deterministic catalytic synthesis: mean $T$-count over 512 random angles at $L = 5,7,9$, reduction at $L = 9$ relative to no catalyst, and slope over $5 \leq L \leq 9$ relative to plain Clifford+$T$ ($95\,\%$ bootstrap interval) against the growth-rate prediction.

| Bank | $L = 5$ | $L = 7$ | $L = 9$ | Reduction | Slope ratio | $1/\log_2 \rho_B$ | Deviation |
| --- | --- | --- | --- | --- | --- | --- | --- |
| none (Clifford+$T$) | 15.06 | 21.34 | 27.54 | – | 1 | 1.000 | – |
| $\Gamma_3$ | 7.38 | 11.95 | 16.17 | 41 % | 0.739 (0.711–0.773) | 0.556 | $+33\,\%$ |
| $B_+$ | 5.85 | 11.72 | 17.41 | 37 % | 0.939 (0.897–0.982) | 0.643 | $+46\,\%$ |
| $B_+ \otimes B_-$ | 4.38 | 7.29 | 12.19 | 56 % | 0.621 (0.587–0.656) | 0.572 | $+9\,\%$ |
| $\Gamma_3 \otimes B_+$ | 4.97 | 7.93 | 12.98 | 53 % | 0.676 (0.644–0.713) | 0.515 | $+31\,\%$ |
| $\mathcal{B}_3$ | 3.97 | 6.10 | 9.96 | 64 % | 0.462 (0.437–0.488) | 0.491 | $-6\,\%$ |
| $\mathcal{B}_5$ | 3.60 | 5.38 | 7.98 | 71 % | 0.350 (0.333–0.369) | 0.474 | $-26\,\%$ |

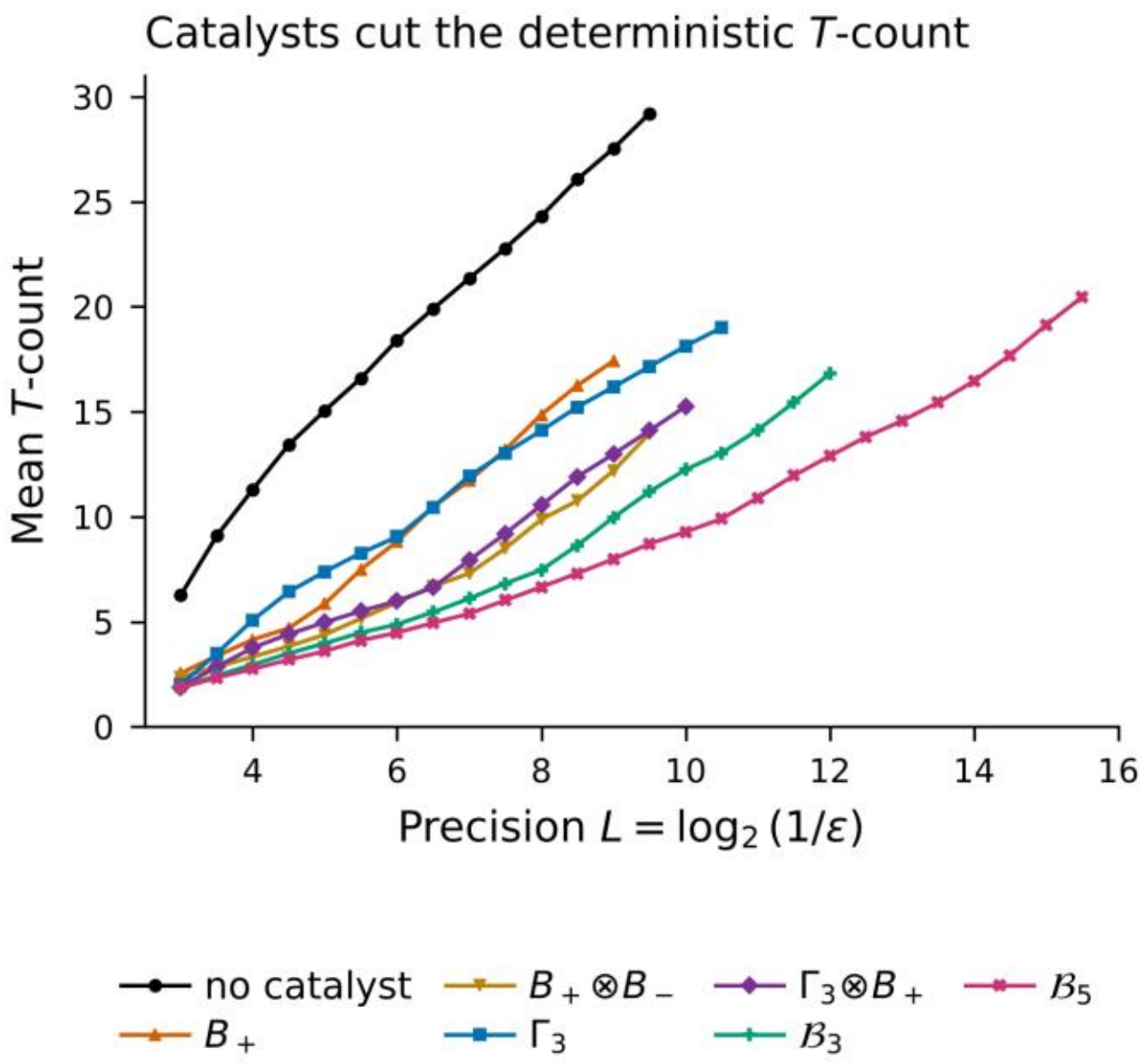

**Figure 2.** Deterministic, measurement-free catalytic synthesis: mean $T$-count of the cheapest word within diamond distance $2^{-L}$ of $R_z(\theta)$ over 512 random angles. Curves end where the search no longer solves every angle. The costs are upper bounds from a meet-in-the-middle search.

# Saturation of single-qubit kickback catalysis

Equation (1) shows how a new catalyst enters: each irrational generator multiplies $F_B + 1$ by $1 + 2\sum_k x^{\nu_k}$, where $\nu_k$ is the price of its $k$-th multiple, evaluated at $x = 1/\rho_B$. For $\mathcal{B}_3$, $x \approx 0.244$: a generator priced $|k| + 2$ contributes a factor $1.04$; one whose first use costs five $T$ gates contributes about $1.002$.

Taking the hypothesis (3) at face value for mixed fallback, where it held to within about $5\,\%$, we can estimate what remains. Adding to $\mathcal{B}_3$ all 53 further kickback phases found up to $T$-count $11$, each with the prices of its multiples, raises $\rho$ from 4.103 to 4.132 and lowers the predicted slope by 0.49 %. Single-qubit kickback catalysis is therefore nearly exhausted by $\mathcal{B}_3$. Further gains must come from catalysts of another kind, such as the entangled $C_7$; each additional generator priced $|k| + 2$ lowers the predicted slope by a few per cent, with diminishing returns. Anchored to the published no-catalyst slope $0.580$, the prediction is $0.285$ for $\mathcal{B}_3$ and 0.275, 0.267, 0.261 with one, two and three such generators added. The published $0.279$ for $\mathcal{B}_5$, which is $\mathcal{B}_3$ with one such generator, fits this picture.

Table 6 sets the constructions against the lower bounds of Ref. [1]. If (2) gave the true leading constants for these banks, they would be $1/(2\log_2 \rho_B)$, far above the bounds, whose coefficient halves with every catalyst qubit. We stress that the fitted slopes include lower-order terms and are not asymptotic constants, as already noted in Ref. [1].

**Table 6.** Leading coefficients of $\log_2(1/\varepsilon)$: worst-case lower bound of Ref. [1] for an $m$-qubit bank, published two-parameter fit, and the value $1/(2\log_2 \rho_B)$ suggested by the growth rate.

| $m$ | Bank | Lower bound | Published fit | $1/(2\log_2 \rho_B)$ | Fit / bound |
| --- | --- | --- | --- | --- | --- |
| 0 | none (Clifford+$T$) | 0.3932 | 0.580 | 0.5000 | 1.5 |
| 1 | $\Gamma_3$ | 0.1966 | 0.327 | 0.2779 | 1.7 |
| 3 | $\mathcal{B}_3$ | 0.0492 | 0.290 | 0.2455 | 5.9 |
| 5 | $\mathcal{B}_5$ | 0.0123 | 0.279 | 0.2369 | 22.7 |

# Supplying the catalysts

**Proposition 4** (Exactly preparable catalysts are useless)**.** *Let $U \in U(2)$ have entries in $\mathbb{Z}[\omega, 1/2]$ and let its eigenvector $c$ be proportional to a vector over $\mathbb{Q}(\omega)$. Then the kickback phase is a multiple of $\pi/4$.*

**Corollary 1.** *$\Gamma_3$ and $B_\pm$ cannot be produced exactly by Clifford+$T$ circuits with stabiliser inputs, Pauli measurements and postselection: their Bloch components $1/\sqrt{3}$ and $-1/\sqrt{7 \pm 4\sqrt{2}}$ are not in $\mathbb{Q}(\sqrt{2})$.*

So every useful kickback catalyst has to be approximated. The error does not accumulate:

**Proposition 5** (Imperfect catalyst)**.** *Let a circuit use a catalyst qubit only through repetitions $(W_U)^k$ of one kickback gadget, possibly chosen adaptively, and let the catalyst start in any state $\tilde{\rho}$ with $p = \langle c^\perp | \tilde{\rho} | c^\perp \rangle$. Then the channel on the remaining qubits is $(1 - p)\mathcal{A}_\theta + p\,\mathcal{A}_{-\theta}$, where $\mathcal{A}_{\pm\theta}$ is the circuit with every gadget replaced by $P(\pm k\theta)$. Its diamond distance from the ideal circuit is at most $2p$, whatever the number of uses.*

That a catalyst is prepared once at a fixed error budget is standard for phase-gradient states [17]; Proposition 5 gives the exact channel for kickback catalysts and shows that only the population $p$ matters. A catalyst qubit can be prepared by one rotation synthesised without catalysts. With the published fits, the bank then pays for itself after a handful of rotations (Table 7). In $T$-count the catalysts are almost free;

their real price is the extra logical qubits held for the whole computation and the fact that one copy serves one rotation at a time.

**Table 7.** Break-even number of rotations when each catalyst qubit is prepared once by one rotation synthesised without catalysts at the same precision (expected $T$-counts from the two-parameter fits of Ref. [1]).

| $\varepsilon$ | none | $\Gamma_3$ | $\mathcal{B}_3$ | $\Gamma_3$ pays off after | $\mathcal{B}_3$ pays off after | $\mathcal{B}_3$ beats $\Gamma_3$ after |
| --- | --- | --- | --- | --- | --- | --- |
| $10^{-4}$ | 5.97 | 4.40 | 4.13 | 4 | 10 | 46 |
| $10^{-6}$ | 9.82 | 6.57 | 6.06 | 4 | 8 | 39 |
| $10^{-8}$ | 13.67 | 8.74 | 7.99 | 3 | 8 | 37 |
| $10^{-10}$ | 17.53 | 10.91 | 9.91 | 3 | 7 | 36 |
| $10^{-12}$ | 21.38 | 13.09 | 11.84 | 3 | 7 | 35 |

# Discussion

**Why one protocol and not the other.** Mixed fallback needs two attempts whose success angles straddle the target within $\sqrt{\varepsilon}$, with any success probability bounded away from zero. This is a one-dimensional matching problem over a positive fraction of all operators of a given cost, and it only requires their success angles to be spread without large gaps. Deterministic synthesis asks for an operator within $\varepsilon$ of a point on the circle of $z$-rotations in a three-dimensional group. That is a statement about fine-scale covering near a special set, the regime where even golden gate sets are known to lose a constant factor for some targets [15, 16]. Our data show that for catalytic gate sets the loss is not a constant.

**What the overhead factor measures.** In the mixed-fallback data the bank enters only through $\rho_B$, and the protocol only through $\kappa$: $1.16$–$1.18$ for the compiler of Ref. [1] and 1.28–1.36 for our simpler optimiser. A value $\kappa > 1$ is expected at finite precision, because a failed attempt with probability $1 - p$ costs a further synthesis and because the search for a straddling pair has to go a few cost levels beyond the first level at which candidates exist. Whether $\kappa \to 1$ as $\varepsilon \to 0$, which is what (2) asserts, is open.

**Open problems.** (i) Prove Conjecture 1, for instance by a ping-pong argument on a tree for the valuation at which the eigenvalue ratio of $THTSHT$ is not a unit. (ii) Prove (2), or the weaker statement that success angles of $G_B$ have no gaps much larger than their mean spacing. (iii) Find lower bounds for adaptive catalytic protocols that depend on the prices of the catalytic phases and not only on the number of catalyst qubits. (iv) Classify multi-qubit kickback catalysts at low $T$-count; Section 7 suggests that this is where the remaining gain lies. (v) Determine the true exponent of deterministic synthesis for $G_{\Gamma_3}$.

**Limitations.** The mixed-fallback optimiser is an idealised model; without catalysts its cost exceeds the published fit by up to 1.46 $T$ gates in the fitted range, and its slope ratios deviate from the prediction by a statistically significant 1.6–5.5 %. Slopes are fitted over $12 \leq L \leq 26$, depend on the window (Table 8) and are not asymptotic constants. The bootstrap intervals resample target angles and do not include the uncertainty of the mean-field correction cost. The deterministic search reaches only $L \approx 9$–$10$ for most banks and returns upper bounds. Equality in Theorem 1 is unproved beyond $\Gamma_3$. Prices of composite phases are taken to be additive, as in Ref. [1]; cheaper circuits for composite phases would raise $\rho_B$. The saturation estimate inherits the heuristic status of (3) and uses a floating-point catalogue of phases up to $T$-count $11$.

**Acknowledgements.** This work continues a line on stochastic compilation [18, 19]. The author used Claude (Anthropic) for literature search, code and visualization of results. Code and data to reproduce every table and figure accompany the paper.

# Appendix A. Proofs

*Proof of Lemma 1.* Write $Qc = \mu c^{\perp}$; then $Qc^{\perp} = \mu^{-1}c$ because $Q^2 = I$. On $|0\rangle \otimes c$ the circuit applies $U$, giving $\lambda$. On $|1\rangle \otimes c$ it applies $-QUQ$, and $QUQc = \mu\lambda' Qc^{\perp} = \lambda' c$, giving $-\lambda'$. The relative phase is $-\lambda'/\lambda$. On $c^{\perp}$ the roles of $\lambda, \lambda'$ are exchanged. $Z$ and controlled Paulis are Clifford. ▫

*Proof of Lemma 2.* $\langle c|Q|c\rangle = \hat{n} \cdot \hat{e}_Q$ since $|c\rangle\langle c| = (I + \hat{n} \cdot \vec{\sigma})/2$, and in dimension two $Qc \perp c$ iff $Qc \propto c^{\perp}$. Further $\mathrm{tr}(QU) = -2ie^{i\phi}\sin(\alpha/2)\,\hat{n} \cdot \hat{e}_Q$ with $\sin(\alpha/2) \neq 0$. ▫

*Proof of Lemma 3.* $|\mathrm{tr}U|^2$ is real and lies in $\mathbb{Q}(\omega)$, hence in $\mathbb{Q}(\sqrt{2})$, and equals $4\cos^2(\alpha/2)$. $U$ has finite projective order iff $\alpha = 2\pi a/b$ in lowest terms. Then $2\cos\alpha$ generates the maximal real subfield of $\mathbb{Q}(\zeta_b)$, of degree $\varphi(b)/2$ for $b \geq 3$, so $\varphi(b) \leq 4$ and $b \in \{1,2,3,4,5,6,8,10,12\}$. The values $b = 5,10$ and $b = 12$ give $\mathbb{Q}(\sqrt{5})$ and $\mathbb{Q}(\sqrt{3})$ and are excluded; the remaining ones give $2\cos\alpha \in \{2, -2, -1, 0, 1, \pm\sqrt{2}\}$. ▫

*Proof of Lemma 4.* In $SO(3)$, $T^{-1}(THTSHT)T = HTSHS = (HTH)(HSH)S = R_x(\pi/4)\,c_3$ with $c_3 = R_x(\pi/2)R_z(\pi/2)$ a Clifford of order three, $c_3\hat{z} = -\hat{y}$, so that $\hat{x}$, $c_3\hat{x}$, $c_3^2\hat{x}$ are the three coordinate axes up to sign. Hence $U^k = R_z(\pi/4)R_x(\pi/4)R_{c_3x}(\pi/4)\cdots R_{c_3^{k-1}x}(\pi/4)R_{c_3^k z}(-\pi/4)\,c_3^k$, a word of $k + 2$ syllables with distinct adjacent axes. By uniqueness of the Matsumoto–Amano normal form [12, 13] its $T$-count is $k + 2$. The second operator is identical with $R_x(-\pi/4)$. ▫

*Proof of Theorem 1.* The price function satisfies $\nu(-\varphi) = \nu(\varphi)$ and $\nu(\varphi_1 + \varphi_2) \leq \nu(\varphi_1) + \nu(\varphi_2)$ on formal labels $(j, k_1, \ldots, k_g)$; counting formal labels can only enlarge $F_B$. Fix one real lift of each class; another lift differs by a Clifford. Take a minimal-cost word $O_0R_z(\psi_1)O_1 \cdots R_z(\psi_m)O_m$. Using $OR_z(\psi)O^{-1} = R_{O\hat{z}}(\psi)$ and $R_{-a}(\psi) = R_a(-\psi)$, move all Cliffords to the right at no cost. Merge adjacent syllables with equal axes; the cost does not increase, and a merged phase equal to zero modulo $\pi/2$ is a Clifford that is moved right again. By minimality the process ends with alternating axes and the same cost. Such words are counted by $3F_B(2F_B)^{m-1}$. Writing $a_t$ for the coefficients of $3F_B/(1 - 2F_B)$ and $F_B = \sum_s f_s\, x^s$, one has $a_t = 3f_t + \sum_s 2\, f_s a_{t-s}$, and induction with $\sum_s 2\, f_s \rho^{-s} = 1$ gives $a_t \leq 3/2\, \rho^t$. ▫

*Proof of Proposition 3.* If $R_z(\vartheta_1)$ and $R_z(\vartheta_2)$ are within $\varepsilon$ of the same element, then $2\sin(|\vartheta_1 - \vartheta_2|/2) \leq 2\varepsilon$, so one element serves angles in an interval of length at most $2\arcsin\varepsilon \leq \pi\varepsilon$. Covering $[0,2\pi)$ needs at least $2/\varepsilon$ elements, and at most $24 \sum_{s \leq t} N_B\,(s) = O(\rho_B^{\,t})$ have cost $\leq t$. ▫

*Proof of Proposition 4.* $\lambda = \langle c|U|c\rangle/\langle c|c\rangle \in \mathbb{Q}(\omega)$ is a root of the monic polynomial $x^2 - \mathrm{tr}(U)x + \det U$ over the integrally closed ring $\mathbb{Z}[\omega, 1/2]$, so $\lambda \in \mathbb{Z}[\omega, 1/2]$, and likewise $\lambda' = \mathrm{tr}U - \lambda$. Complex conjugation is central in the abelian group $\mathrm{Gal}(\mathbb{Q}(\omega)/\mathbb{Q})$, so every conjugate $\sigma(U)$ is unitary and $|\sigma(\lambda)| = 1$ for all $\sigma$. The prime $\mathfrak{p} = (1 - \omega)$ is the only one above $2$ and is stable under conjugation, hence $v_{\mathfrak{p}}(\lambda) = v_{\mathfrak{p}}(\bar{\lambda})$, while $\lambda\bar{\lambda} = 1$ forces their sum to vanish. Thus $\lambda$ is a unit of $\mathbb{Z}[\omega]$ with all conjugates of modulus one, a root of unity by Kronecker’s theorem, i.e. a power of $\omega$; so is $\lambda'$, and $e^{i\theta} = -\lambda'/\lambda$ is a power of $\omega$. ▫

*Proof of Corollary 1.* Amplitudes of such outputs lie in $\mathbb{Q}(\omega)$ up to normalisation, so $\langle Z\rangle \in \mathbb{Q}(\sqrt{2})$. For $\Gamma_3$, $\langle Z\rangle = 1/\sqrt{3}$. For $B_{\pm}$, $\langle Z\rangle = -1/r_{\pm}$ with $r_{\pm}^2 = 7 \pm 4\sqrt{2}$, and $(a + b\sqrt{2})^2 = 7 \pm 4\sqrt{2}$ would require $a^4 - 7a^2 + 8 = 0$, which has no rational root. ▫

*Proof of Proposition 5.* By Lemma 1, $(W_U)^k = \lambda^k P(k\theta) \otimes \Pi_c + \lambda'^k P(-k\theta) \otimes \Pi_\perp$. Every Kraus operator of the circuit is therefore $K_i = K_i^+ \otimes \Pi_c + K_i^- \otimes \Pi_\perp$, where $K_i^\pm$ is the corresponding Kraus operator of $\mathcal{A}_{\pm\theta}$ up to a phase depending only on $i$. Tracing out the catalyst removes the cross terms since $\mathrm{tr}(\Pi_c \tilde{\rho}\, \Pi_\perp) = 0$. The bound follows from $\| \mathcal{A}_\theta - \mathcal{A}_{-\theta} \|_\diamond \leq 2$. For several single-qubit catalysts with infidelities $p_j$ the same argument gives $2 \sum_j p_j$. ▫

# Appendix B. Numerical methods and status of claims

**Enumeration.** Group elements are stored as $SO(3)$ matrices in double precision; normal-form words are generated level by level in cost, and their number is asserted against the coefficients of $1 + 3F_B/(1 - 2F_B)$ at every level. The classification of Proposition 1 uses integer arithmetic in $\mathbb{Z}[\omega]$ with denominators $\sqrt{2}^k$ and Chebyshev recursion for $\tau(U^k)$.

**Mixed fallback.** Parameters: probability threshold $0.6$, window $|\delta| \leq \sqrt{32\varepsilon}$, Pareto pruning of candidates in $(|\delta|, p)$ per cost level and side, search depth two levels beyond the first level at which admissible candidates exist on both sides, correction levels $L - \{0,2,\ldots,10\}$, two self-consistency iterations on 128 angles followed by the final run. A search is flagged as limited by $t_{\max}$ if the stopping level exceeds $t_{\max}$; precisions at which $2\,\%$ or more of the searches are flagged for any bank are excluded from the fits, which sets the upper end $L = 26$ of the window. The lower end $L = 12$ was fixed in a preliminary run with a stricter probability threshold. Slopes are ordinary least squares on the mean cost over the grid $L = 12,\ldots,26$ in steps of one; intervals are $95\,\%$ percentile bootstrap over angles ($2000$ resamples) with the same resampling for all banks. Table 8 shows how the result changes with the window.

*Robustness checks* (first 128 angles of the main run). (i) The main run starts the self-consistent iteration from $\bar{C}(L) = 0.55L/\log_2 \rho_B$, which contains the hypothesis under test. Restarting from $\bar{C} = 0$ and from the bank-independent $\bar{C}(L) = 0.55L$ and iterating four times gives mean costs that agree with each other within 0.003 $T$ for every bank and every $4 \leq L \leq 28$, and with the main run on the same angles within 0.01 $T$ for $12 \leq L \leq 26$. (ii) With a reduced enumeration depth, searching four instead of two cost levels beyond the first admissible pair changes the mean cost by less than 0.003 $T$ (no catalyst at $L = 12,18,22$; $\Gamma_3$ at $L = 14$; $\mathcal{B}_3$ at $L = 12$). (iii) Admitting candidates with success probability down to $0.5$ instead of $0.6$ changes the mean cost by less than 0.006 $T$ (no catalyst at $L = 12,18,22$; $\mathcal{B}_3$ at $L = 12,16$).

**Table 8.** Sensitivity to the fit window: deviation (in per cent) of the measured mixed-fallback slope ratio from $1/\log_2 \rho_B$, and the range of $\kappa$ over the seven banks. The main text uses $12 \leq L \leq 26$.

| Bank | 8–26 | 10–26 | 12–26 | 14–26 | 16–26 | 12–22 |
| --- | --- | --- | --- | --- | --- | --- |
| $\Gamma_3$ | −1.7 | −3.7 | −4.7 | −5.8 | −5.3 | −4.6 |
| $B_+$ | −3.3 | −4.5 | −4.4 | −5.5 | −7.6 | −2.2 |
| $B_+ \otimes B_-$ | +0.8 | −0.9 | −1.6 | −2.6 | −4.0 | +1.1 |
| $\Gamma_3 \otimes B_+$ | −2.9 | −5.1 | −5.5 | −5.5 | −6.3 | −5.9 |
| $\mathcal{B}_3$ | −0.9 | −3.4 | −4.1 | −5.0 | −6.1 | −3.3 |
| $\mathcal{B}_5$ | −0.9 | −2.9 | −3.7 | −4.7 | −6.3 | −2.3 |
| $\kappa$ range | 1.31–1.37 | 1.29–1.36 | 1.28–1.36 | 1.28–1.36 | 1.24–1.34 | 1.30–1.40 |

**Deterministic synthesis.** Products $M_1 O M_2$ of two normal-form words with a Clifford $O$ are matched by a $k$-d tree on the directions they assign to the $z$-axis; all splits of the total cost are used, and single catalytic phases are added separately. Costs are upper bounds.

**Table 9.** Status of the claims made in this paper.

| Claim | Status |
| --- | --- |
| $U$ yields a kickback catalyst iff $\mathrm{tr}(QU) = 0$ for a Pauli $Q$; finite-order criterion | Proved (Lemmas 2, 3) |
| $\Gamma_3$, $B_\pm$ realise all kickback phases at $T$-count $\leq 4$; list of classes up to $T$-count 12 | Exact computation (Proposition 1) |
| $T$-count of $U^k$ is $k + 2$ for the $B_\pm$ operators | Proved (Lemma 4) |
| Normal form of $G_B$; $N_B(t) \leq [x^t]\big(1 + 3F_B/(1 - 2F_B)\big) \leq 3/2\,\rho_B^t$ | Proved (Theorem 1) |
| Equality in the counting bound for $\Gamma_3$ | Known theorem [10] |
| Equality for the other banks up to the enumerated depth | Floating-point enumeration with stated margins (Proposition 2) |
| Equality for all $t$; amalgam structure of $G_B$ | Conjecture 1 |
| Deterministic words need cost $\geq \log_{\rho_B}(1/\varepsilon) - O(1)$ | Proved for words in Cliffords and priced phases (Proposition 3) |
| Mixed-fallback slope $= \kappa/(2\log_2 \rho_B)$ with $\kappa$ independent of the bank | Heuristic. Published fits: ratios within 2 %. Our optimiser: $\kappa = 1.28$–$1.36$; ratios 1.6–5.5 % below prediction, statistically significant |
| The same scaling for deterministic catalytic synthesis | Refuted numerically for $5 \leq L \leq 9$ |
| Catalysts lower the mean deterministic $T$-count by 37–71 % at $L = 9$ | Numerical; costs are upper bounds |
| Single-qubit kickback catalysis is nearly saturated by $\mathcal{B}_3$ ($-0.49$ %) | Conditional on the growth-rate hypothesis; floating-point catalogue up to $T$-count 11 |
| Exactly preparable kickback catalysts give only multiples of $\pi/4$; $\Gamma_3$, $B_\pm$ are not exactly preparable | Proved (Proposition 4, Corollary 1) |
| A catalyst of infidelity $p$ contributes at most $2p$ to the total error | Proved (Proposition 5); checked numerically up to 200 uses |
| Break-even numbers of Table 7 | Arithmetic on published fits under the stated preparation model |
| Asymptotic leading constants of any protocol | Not claimed |

# References

[1] D. Motlagh and U. Azad, Cheaper Clifford+$T$ rotation synthesis with improved catalysts, arXiv:2612.13839 (2026).

[2] N. J. Ross and P. Selinger, Optimal ancilla-free Clifford+$T$ approximation of $z$-rotations, Quantum Inf. Comput. **16**, 901 (2016), arXiv:1403.2975.

[3] A. Bocharov, M. Roetteler, and K. M. Svore, Efficient synthesis of universal repeat-until-success quantum circuits, Phys. Rev. Lett. **114**, 080502 (2015), arXiv:1404.5320.

[4] A. Bocharov, M. Roetteler, and K. M. Svore, Efficient synthesis of probabilistic quantum circuits with fallback, Phys. Rev. A **91**, 052317 (2015), arXiv:1409.3552.

[5] M. B. Hastings, Turning gate synthesis errors into incoherent errors, Quantum Inf. Comput. **17**, 488 (2017), arXiv:1612.01011.

[6] E. Campbell, Shorter gate sequences for quantum computing by mixing unitaries, Phys. Rev. A **95**, 042306 (2017), arXiv:1612.02689.

[7] V. Kliuchnikov, K. Lauter, R. Minko, A. Paetznick, and C. Petit, Shorter quantum circuits via single-qubit gate approximation, Quantum **7**, 1208 (2023), arXiv:2203.10064.

[8] M. Amy, M. Crawford, A. N. Glaudell, M. L. Macasieb, S. S. Mendelson, and N. J. Ross, Catalytic embeddings of quantum circuits, arXiv:2305.07720 (2023).

[9] M. Beverland, E. Campbell, M. Howard, and V. Kliuchnikov, Lower bounds on the non-Clifford resources for quantum computations, Quantum Sci. Technol. **5**, 035009 (2020), arXiv:1904.01124.

[10] C. Radin and L. Sadun, Subgroups of $SO(3)$ associated with tilings, J. Algebra **202**, 611 (1998), arXiv:math/9601202.

[11] C. Radin and L. Sadun, On 2-generator subgroups of $SO(3)$, Trans. Amer. Math. Soc. **351**, 4469 (1999), arXiv:math/9706203.

[12] K. Matsumoto and K. Amano, Representation of quantum circuits with Clifford and $\pi/8$ gates, arXiv:0806.3834 (2008).

[13] B. Giles and P. Selinger, Remarks on Matsumoto and Amano’s normal form for single-qubit Clifford+$T$ operators, arXiv:1312.6584 (2013).

[14] S. Forest, D. Gosset, V. Kliuchnikov, and D. McKinnon, Exact synthesis of single-qubit unitaries over Clifford-cyclotomic gate sets, J. Math. Phys. **56**, 082201 (2015), arXiv:1501.04944.

[15] P. Sarnak, Letter to Scott Aaronson and Andy Pollington on the Solovay–Kitaev theorem and golden gates (2015).

[16] O. Parzanchevski and P. Sarnak, Super-golden-gates for $PU(2)$, Adv. Math. **327**, 869 (2018), arXiv:1704.02106.

[17] C. Gidney, Halving the cost of quantum addition, Quantum **2**, 74 (2018), arXiv:1709.06648.

[18] Y. Kotukh, Sub-cubic quantum gate synthesis via stochastic commutator decomposition, arXiv:2605.02051 (2026).

[19] O. Maupin *et al.*, Solovay Kitaev algorithm and randomized compilation, arXiv:2503.14788 (2025).